\documentclass[twocolumn]{aastex631}
\usepackage{subfigure}
\usepackage{amsmath}
\usepackage{multirow}
\usepackage{comment}

\newcommand{\FT}[1]{\textcolor{black}{#1}}
\newcommand{\fmaz}[1]{#1}

\begin{document}
\title{Probing Ionized Gas and Applicability of H67$\alpha$ Line Emission as Thermal Free-Free Tracer in the Galactic Center}

\author[0000-0003-3390-4893]{Farideh Mazoochi}
\affiliation{Institute for Research in Fundamental Sciences (IPM), School of Astronomy, Tehran, Iran}

\author[0000-0002-0377-0970]{Fatemeh S. Tabatabaei}
\affiliation{Institute for Research in Fundamental Sciences (IPM), School of Astronomy, Tehran, Iran}
\affiliation{I. Physik. Institut, University of Cologne, D-50937 Cologne, Germany}

\author[0000-0001-8224-1956]{Juergen Ott}
\affiliation{National Radio Astronomy Observatory, P.O. Box O, 1003 Lopezville Road, Socorro, NM 87801, USA}

\author[0000-0002-8351-3877]{Volker Ossenkopf-Okada}
\affiliation{I. Physik. Institut, University of Cologne, D-50937 Cologne, Germany}

\author[0000-0003-4468-761X]{Andreas Brunthaler}
\affiliation{Max-Planck Institut f\"ur Radioastronomie, Auf dem H\"ugel 69, D-53121 Bonn, Germany}

\author[0000-0001-6010-6200]{Sergio Dzib}
\affiliation{Max-Planck Institut f\"ur Radioastronomie, Auf dem H\"ugel 69, D-53121 Bonn, Germany}

\author[0000-0002-3866-414X]{Yan Gong}
\affiliation{Purple Mountain Observatory and Key Laboratory of Radio Astronomy, Chinese Academy of Sciences, Nanjing 210008, China}



\begin{abstract}
The innermost kiloparsec of galaxies is crucial to their formation and evolution. The Central Molecular Zone (CMZ) of the Milky Way provides a unique laboratory for detailed studies of structure formation under extreme astrophysical conditions. Severe optical dust extinction necessitates using radio and infrared windows to investigate its thermal and nonthermal emissions. Here, we evaluate the radio recombination line (RRL) H67$\alpha$ observed with the Australia Telescope Compact Array (ATCA) as an extinction-free tracer of thermal processes in the ionized gas of Sgr\,A, Sgr\,B, and the Radio Arc. Comparing with 1.3\,GHz MeerKAT radio continuum (RC) data, we find that the thermal free-free emission traced by H67$\alpha$ is overestimated in parts of RRL-detected regions. This excess can mainly originate from either 1) stimulated RRL emission or 2) optical thickness of the ionized gas to 1.3 GHz continuum emission. By analyzing the RRL line ratio (H67$\alpha$/H66$\alpha$) and the radio spectral index, we show that the excess is primarily driven by stimulated H67$\alpha$ emission in Sgr B1, whereas it is mainly caused by optical thickness in Sgr\,B2. We also note that the use of the stimulated RRL emission as a thermal tracer does not always result in an excess of the thermal fraction. In the end, using the H67$\alpha$ RRL, the median thermal fraction at 1.3\,GHz in dense ionized regions of the CMZ under LTE and optically thin conditions is 57.7\%.

\end{abstract}

\keywords{Galactic Center --- ISM --- Thermal and Nonthermal }

\section{Introduction} \label{sec.intro}

\FT{Studying the radio continuum (RC) emission provides important information about energy balance and structure formation in the interstellar medium (ISM) of galaxies \citep[see e.g.,][and references therein]{taba_26}.} The RC emission includes both thermal (free-free) and nonthermal (synchrotron) components. The free-free emission originates from the warm ionized medium, \FT{including} HII regions surrounding massive stars. In the optically thin condition ($\tau_{\nu} \ll 1$), its spectral energy distribution follows a nearly flat power-law with a spectral index of about $-0.1$ ($S_{\nu} \propto \nu^{-0.1}$). Synchrotron emission at radio wavelengths is produced by cosmic ray electrons (CREs) spiraling around magnetic fields in the ISM. In the optically thin condition, this radiation follows a power-law spectrum characterized \FT{by a nonthermal spectral index, $\alpha_n$ ($S_{\nu} \propto \nu^{\alpha_n}$), which represents the energy power-law index of cosmic ray electrons in the ISM and can change depending on acceleration/cooling mechanism and propagation of these relativistic particles in galaxies \citep[e.g.,][]{longair2010high,nasirzadeh2024radio}. On galactic scales,  the nonthermal component typically dominates the RC emission in normal star-forming galaxies \citep{condon1992radio,tabatabaei2017radio} at frequencies below $\sim$10\,GHz. Separating the two components is the first step to address several fundamental questions, such as the possible role of magnetic fields and cosmic rays in the evolution of galaxies \citep{ghasemi2022evolution,taba_26}}. 

Various methods are applied to separate Galactic or extragalactic RC emissions. In some multi-wavelength studies, the lower frequency is assumed to be the nonthermal component, and higher frequencies are taken as the thermal component \citep[e.g.,][]{meng2019physical}. In more precise works, the separation of two components has been accomplished by assuming a constant spectral index with spectral energy distribution (SED) fitting \citep{1984A&A...135..213K,2005MNRAS.360.1545P}. However, with this method, due to variations in the spectral index by energy loss of CREs in their interaction with matter and energies \citep{longair2010high}, the nonthermal emission is underestimated or overestimated, specifically in resolved studies.
\FT{Other methods use the infrared continuum emission as a free-free emission tracer \citep[e.g.,][]{basu2012low,vargas2018chang}, which can lead to overestimates depending on the heating source of dust emission. 
Using recombination lines as thermal radio tracers is the most reliable separation technique in resolved studies \citep{tabatabaei2007high}}. Free-free emission emanates from ionized regions, and recombination lines can be tracers of ionized gas in galaxies. This method has been applied to map the components of RC emission in nearby galaxies, using a de-reddened H$\alpha$ recombination line as a tracer for free-free emission, since it is the strongest recombination line \citep{tabatabaei2013detailed,tabatabaei2018discovery,hassani2022role}. In addition, radio recombination lines (RRLs) are used to study thermal emission in dusty regions, such as the Galactic plane \citep{alves2012} and the Galactic Center \citep{mazoochi2026nonthermal}.

\FT{The aim of this paper is to study the application of recombination lines at $\sim$20\,GHz frequency as a tracer of thermal free-free emission in} the center of the Milky Way as a dusty, complicated region. The comprehensive analysis of the RC emission within the inner 200\,pc of the Galaxy reveals a combination of thermal and nonthermal emission \citep[e.g.,][]{law2008green,yusef2012interacting,meng2019physical}. 
Important aspects of accurately measuring thermal emission in this central region involve measuring electron temperature and density, estimating star formation rate, and investigating ISM energy balance \citep{longmore2013variations, moller2023physical, mazoochi2026nonthermal}. 

Within the Galactic Center (GC), the central molecular zone (CMZ) spans the Galactic longitude range from $l=-1^{\circ}$ to $l=1.5^{\circ}$, extending out about 250 pc from  Sgr\,$\rm A^{\star}$. The CMZ contains a molecular gas mass of approximately $3-5\times 10^7 M_{\odot}$ \citep{dahmen1997molecular,ferriere2007spatial}, which accounts for around 5-10\% of the molecular gas mass in the entire galaxy \citep{morris1996galactic,bryant2021episodic}. The CMZ hosts diverse star-forming regions and ISM conditions, including dense molecular clouds and HII regions. For instance, prominent complexes in this region include Sgr\,A, B, C, D, and others. In this survey, our focus is mostly on 
Sgr\,A and Sgr\,B, and the arched filaments. 
Sgr\,A hosts a supermassive black hole, while Sgr\,B is divided into Sgr\,B1 and Sgr B2. Sgr\,B2 contains $\sim$10\% of the CMZ's gas and over 49 HII regions, making it one of the most active star-forming sites in the Galaxy \citep{gaume1995sagittarius}. In contrast, Sgr\,B1 shows little massive star formation \citep{simpson2021sagittarius}; its HII regions likely stem from dispersed ionized sources at a later evolutionary stage than those in Sgr\,B2 \citep{simpson2018sofia}. Near Sgr\,A, the radio arc is bright in radio and submillimeter wavelengths \citep{morris1996galactic,staguhn20192}. It features linear filaments $\sim$40\,pc long and perpendicular to the Galactic plane with nonthermal synchrotron emission and arched filaments curving toward the plane, showing thermal characteristics \citep{yusef1984large,yusef1987linear}. Below these filaments lie the Sickle H\,\textsc{ii} region and the Pistol Nebula. In this study, we collectively refer to this region as the Radio Arc.

\FT{The brightest Balmer line, H$\alpha$ emission, provides an ideal thermal tracer after correcting it for extinction, provided that the optically thin condition holds \citep[$\tau_{\rm H\alpha}<1$,][]{tabatabaei2007high}. Towards the CMZ, $\tau_{\rm H\alpha}\gg1$ and the H$\alpha$ emission is entirely absorbed due to high extinction   \citep[$\rm A_v=20-50$,][]{scoville2003hubble,schultheis2009interstellar}, whereas     
RRLs are not attenuated by dust, which advocates their use as extinction-free thermal tracers in dusty regions or as a means of extinction determination \citep{scoville2003hubble}.} However, RRLs at longer wavelengths are often influenced by masing effects and are stimulated emissions, making them unsuitable as pure tracers of thermal emission \citep{bendo2017tests,meng2019physical}. 

RRLs such as H40$\alpha$ and H50$\alpha$ observed with ALMA at higher frequencies, and H90$\alpha$ and H100$\alpha$ observed with the VLA at lower frequencies, have been widely used to study the morphology of ionized gas, measure electron temperatures and densities, correct for extinction, and trace thermal emission \citep{scoville2003hubble,meng2019physical,mazoochi2026nonthermal}. In this study, we investigate the H67$\alpha$ recombination line from the SWAG survey \citep{krieger2017survey} in the CMZ. As an extinction-free recombination line, H67$\alpha$ has received relatively little attention compared to other RRLs and provides an opportunity to further characterize the ionized gas in this region. 

\FT{The paper is organized as follows. After introducing the IR/radio dataset used in this study in Section~\ref{sec.data} and presenting the distribution of RRLs across the IR and radio backgrounds in Section~\ref{sec:maps}, we utilize the H67$\alpha$ line to trace thermal emission, map nonthermal emission, and derive the thermal fraction in RRL-detected regions in Section~\ref{sec.separation}.} In Section~\ref{sec.discussion}, we discuss parameters like the spectral index, RRL and FIR(Far-IR)-to-radio ratio to investigate the physics of these RRL-detected regions in the CMZ more profoundly. In addition, Section~\ref{subsec:extinction} presents a method for measuring extinction as an initial step toward utilizing recombination lines at shorter wavelengths as thermal tracers, applying the H67$\alpha$ RRL for this purpose. Finally, Section~\ref{sec.conclusion} presents the summary and main findings.

\section{data}\label{sec.data}
To study the center of the Galaxy, we used a combination of radio and IR observations, which are outlined in Table~\ref{table:1} and further explained in order of decreasing wavelength.

\begin{table*}
	\caption{ The summary of data used in this survey}            
	\label{table:1}      
	\centering                          
	\begin{tabular}{c c c c c c}        
		\hline\hline                 
		Data&Frequency& Angular resolution&  RMS noise& Telescope (survey)& Reference\\    
		
		\hline\hline
  		&&&Radio&&\\ 
		\hline                      
          RC&1.3\,GHz& $4^{''}\times 4^{''}$& 4.75$\times10^{-5}$[Jy/beam]& MeerKAT& \cite{heywood20221}\\
          
          RC&4.9\,GHz& $18^{''}\times 18^{''}$& 2.3$\times10^{-3}$[Jy/beam]&VLA+Effelsberg& \cite{brunthaler2021global}\\
          
          	
	   H67$\alpha$(RRL)&21.4\,GHz& $30.7^{''}\times 20.6^{''}$& 0.40 [K.km/s]& ATCA 
		(SWAG)&\cite{krieger2017survey}\\
        
          H66$\alpha$ (RRL)&22.4\,GHz& $28.5^{''}\times 19.4^{''}$& 0.543 [K.km/s]& ATCA 
		(SWAG)&\cite{krieger2017survey}\\

	\hline

		&&&Infrared&&\\
	\hline

 		FIR (160$\mu$m)&1.9\,THz 
            &$12^{''}\times12^{''}$&0.35 [Jy/pixel]&Herschel(Hi-GAL)&\cite{molinari2010hi}\\

           FIR (70$\mu$m) &4.3\,THz &$6^{''}\times6^{''}$&0.14 [Jy/pixel]&Herschel(Hi-GAL)&\cite{molinari2010hi}\\

		MIR (21.3 $\mu m$)&14.1\,THz& 
            $18.3^{''}\times 18.3^{''}$& 1.42$\times10^{-6}$ [W/(m$^{2}$.sr)]& SPIRIT III (MSX)&\cite{price2001midcourse}\\ 

            Pa$\alpha$ (1.87 $\mu m$)&160.3\,THz&$0.2^{''}\times0.2^{''}$&0.55 [$\mu$Jy/pixel]&HST&\cite{2010MNRAS.402..895W}\\

		\hline\hline                                   
	\end{tabular}
\end{table*}

\subsection{Radio Data}
One of the most well-known RC maps of the CMZ was obtained using the L-band receiver of the South African MeerKAT radio telescope. This total intensity map consists of a hexagonal mosaic made up of 16 pointings, covering an area of 6.5 square degrees around the GC. It has an angular resolution of $4^{\prime\prime}$ at the central frequency of 1.3\,GHz \citep{heywood20221}. The calibration uncertainty of this RC emission is estimated to be 5\% \citep{knowles2022meerkat}.

\FT{Besides} the 1.3\,GHz RC map of the MeerKAT telescope, to measure the spectral index, we used the RC emissions at 4.9\,GHz from the GLOSTAR (Global View on Star Formation in the Milky Way) survey \citep{2019A&A...627A.175M,brunthaler2021global,2026A&A...706A.230G}. This survey is a radio continuum and spectral line survey of the Galactic plane, conducted with the Karl G. Jansky Very Large Array (VLA) and the Effelsberg 100-m telescope in C-band (4–8\,GHz) across longitudes -2$^{\circ}$ to +60$^{\circ}$. 
\FT{The VLA and Effelsberg data were merged to recover the missing flux due to missing short spacing of the VLA observations. The flux calibration uncertainty for Effelesberge is estimated to be accurate to be $<$4\% \citep{brunthaler2021global}}. The resulting map has a sensitivity of $\sim$2 mJy\,beam$^{-1}$ and an angular resolution of 18\arcsec.

\FT{We also} used the H67$\alpha$ RRL at 21.4 \, GHz as the thermal emission tracer which was obtained from the SWAG (Survey of Water and Ammonia in the Galactic Center) and observed using the Australia Telescope Compact Array (ATCA). This survey covers the entire CMZ from approximately -1$^{\circ}$ to +2$^{\circ}$ longitude with a latitude of $|b|\le 0.4^{\circ}$. The SWAG survey indicates a general uncertainty of 15\% for the flux density \citep{krieger2017survey}. Additionally, due to the presence of sidelobe artifacts in some parts of H66$\alpha$ line at 22.4\,GHz, we only use this line to evaluate and compare the averaged RRL ratios rather than the absolute intensities.
The synthesized beam size of the H67$\alpha$ and H66$\alpha$ RRL data are 30.72$^{''}$ x 20.60$^{''}$ and $28.54^{''}\times 19.39^{''}$, respectively (spatial resolution of about 1\,pc).

\begin{figure*}[!ht]
    \centering
    \includegraphics[width=\textwidth]{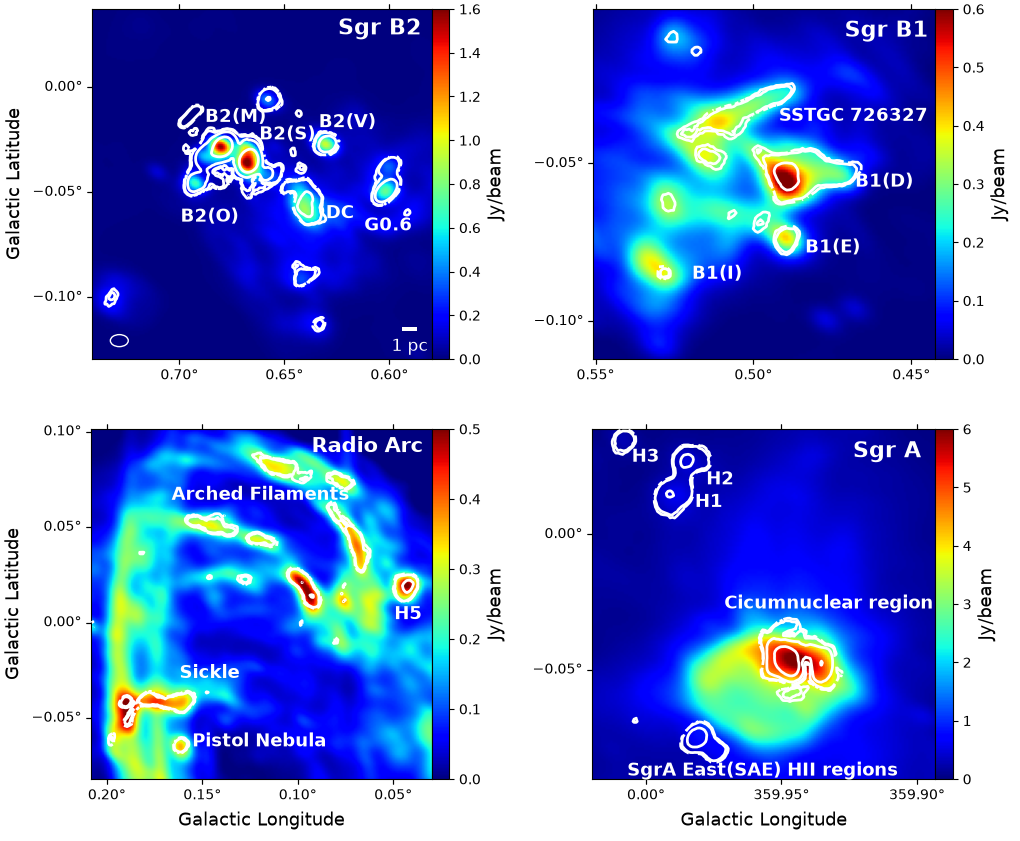}
    \caption{The 1.3\,GHz MeerKAT RC maps of the Sgr~B2, Sgr~B1, Radio Arc and Sgr~A regions overlaid with contours of the H67$\alpha$ RRL emission at $\sim$ 1\,pc resolution. Contour levels are 1, 2, 10, 40 K~km$s^{-1}$, respectively. The beam size of $30\arcsec \times 20\arcsec$ is indicated in the lower left corner of the Sgr~B2 map.  The maps are also labeled with several well-known HII regions.}
    \label{rc:h67contour}    
\end{figure*}

\subsection{IR Data}
\FT{We} used the 70 and 160\,$\mu$m emission of the Herschel infrared Galactic Plane (Hi-GAL) survey \citep{molinari2010hi} \fmaz{to trace the IR counterparts of the RRL-detected regions and study their FIR-to-radio continuum ratios.} This survey maps the Galactic Plane within $|l| \leq 60^{\circ}$ and $|b| \leq 1^{\circ}$ across five wavebands ranging from 70 to 500\,$\mu$m. The 70 and 160\,$\mu$m data \FT{were} obtained using the PACS photometric camera at resolutions of 6$^{''}$ and 12$^{''}$, respectively. 
Calibration uncertainties for these bands are approximately 5\% \citep{molinari2016hi}.

The mid-infrared (MIR) data used in this study to compare with H67$\alpha$ RRL is the 21.3\,$\mu$m emission from the Midcourse Space Experiment (MSX) survey. The data were observed with an infrared telescope, known as SPIRIT III, which is mounted at the center of the spacecraft. The mentioned wavelength corresponds to band E, which has a calibration uncertainty of about 6\%. This survey offers an angular resolution of 18.3$^{''}$ and covers the full Galactic Plane within $|b| \leq 5^{\circ}$ \citep{price2001midcourse}.

\FT{Furthermore}, we also used the Paschen-$\alpha$ (Pa$\alpha$) recombination line, which is observed with the Near Infrared Camera and Multi-Object Spectrometer (NICMOS) instrument aboard the Hubble Space Telescope (HST). The survey maps out a region of 2253 $\rm pc^2$ (416 arcmin$^2$) around the central supermassive black hole (Sgr\,A$^{\star}$) in the 1.87 and 1.90\,$\mu$m narrow bands with a spatial resolution of 0.01\,pc ($0.2^{''}$ full width at half-maximum) at a distance of 8\,kpc and systematic errors of $\sim2$\% \citep{wang2010hst}.

All data in this study are convolved to the lowest resolution, $30\arcsec \times 20\arcsec$, which belongs to RRL data, and
are projected to the same geometry and pixel size in the \textit{Astronomical Image Processing System} (AIPS) software. \fmaz{While interferometric datasets with different baseline coverages can suffer from varying degrees of spatial filtering, the RRL-detected regions in our study have projected physical sizes of $<10$\,pc ($\sim 4.2'$ at $8.2\text{ kpc}$). These scales are smaller than the conservative Largest Angular Scale (LAS) of MeerKAT ($\sim 10'-15'$ in L-band, derived from its $29\text{ m}$ minimum baseline; \citealp{heywood20221}). We therefore expect our results to be less sensitive to the missing diffuse component and does not introduce significant systematic errors into our measurements.} On the other hand, although the ATCA H75 hybrid array configuration used in SWAG survey is not sensitive to emission extending beyond $\sim 1.4'$ ($\sim 3.3\text{ pc}$; \citealp{krieger2017survey}), our main concentration is on compact, dense RRL-emitting regions ($\lesssim 1'$). Missing extended diffuse emission does not affect our main analysis or conclusions, particularly as our focus is on evaluating thermal emission excesses rather than absolute diffuse flux deficits.

To determine the uncertainties and errors ($\sigma$) in the fluxes, $F_{\nu}$, we take into account the calibration uncertainty in percentage ($\sigma_{cal}$) of the instruments and the root mean square noise ($\sigma_{rms}$) of the observed maps. The calculation for $\sigma$ is performed using the formula $\sigma = \sqrt{(F_{\nu}\times\sigma_{cal})^2+\sigma_{rms}^2}$ and it is propagated in other parameters. Through this paper, the errors of reported mean values are the standard deviation divided by the square root of the sample size. 

\section{Distribution of 20\,GHz RRL emission in CMZ} \label{sec:maps}

\fmaz{ RRL emission is observed in ionized regions across the CMZ. This emission is strongest in HII regions with compact and extended structures, as well as in diffuse ionized gas, shock-ionized material, and stellar outflows \citep{law2008green,lu2019star}.}

\FT{Figure~\ref{rc:h67contour} shows the RC maps of Sgr\,B2, Sgr\,B1, Radio Arc, and Sgr\,A regions overlaid with contours of the H67$\alpha$ RRL emission and names of some of the well-known HII regions.} 
This RRL emission is well correlated with the RC emission in star-forming and HII regions, bright parts of the Radio Arc and circumnuclear disk (CND). We note that the strongest H67$\alpha$ emission emerges from  Sgr\,B2\,(S) while the RC flux is highest around Sgr\,A$^{\star}$.

\begin{figure*}[!ht]
    \centering
    \includegraphics[width=\textwidth]{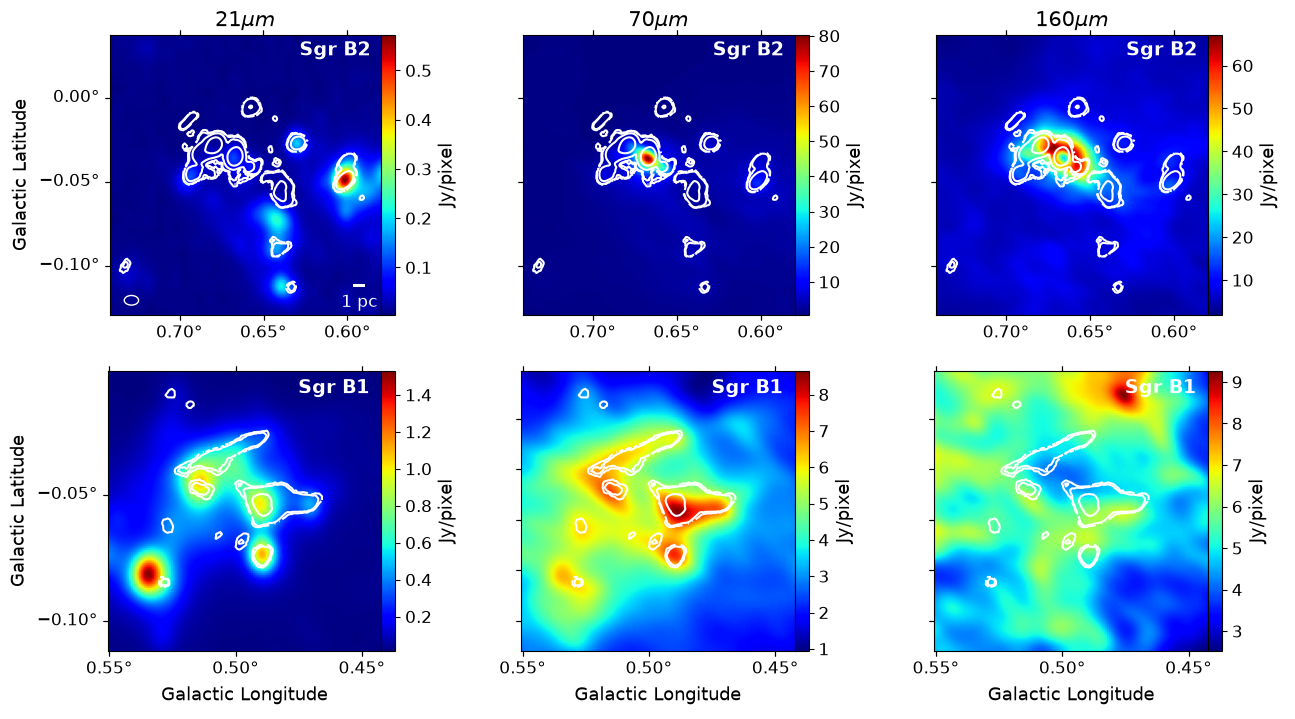}
    \includegraphics[width=\textwidth]{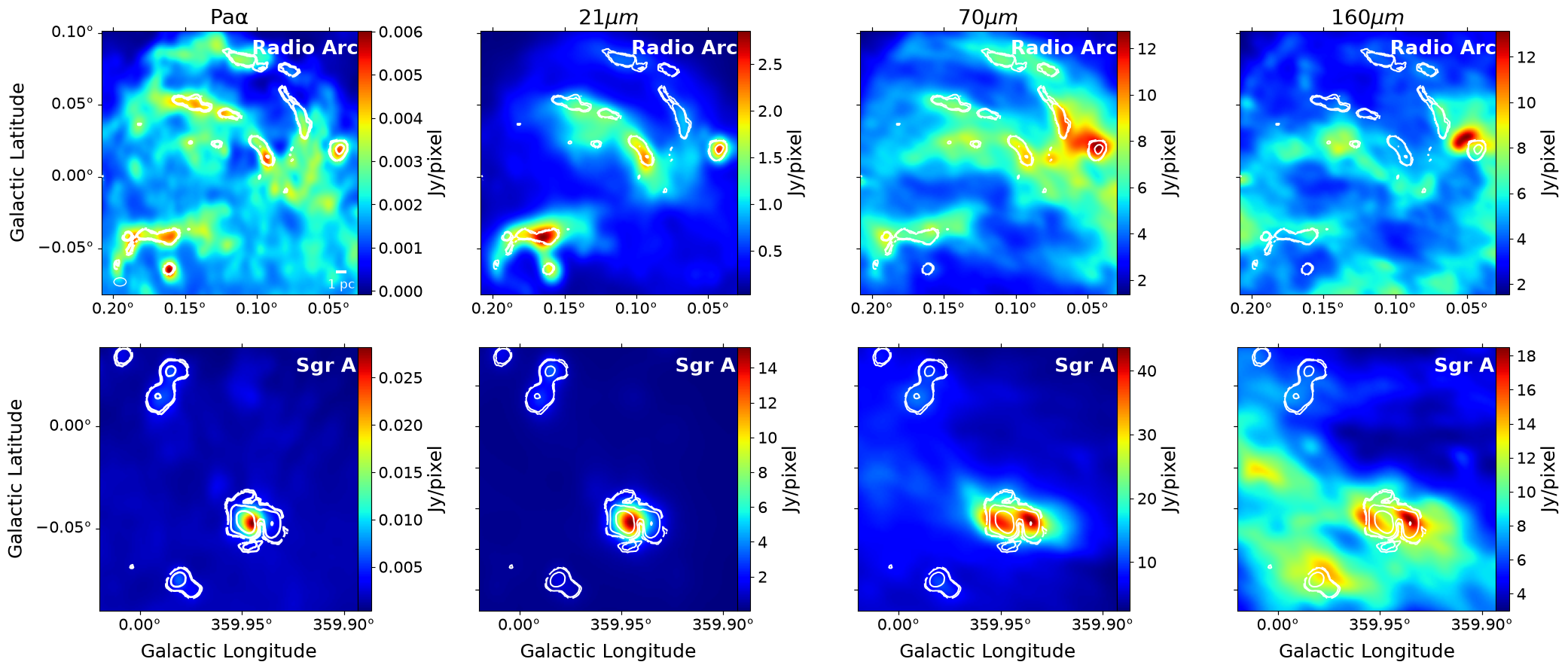}
    \caption{The IR maps of the Sgr\,B2 and Sgr\,B1 with contours of H67$\alpha$ RRL map at $\sim$ 1\,pc resolution (up).The IR maps of the Radio Arc and Sgr~A with contours of H67$\alpha$RRL map at $\sim$ 1\,pc resolution (bottom). Contour levels are 1, 2, 10, 40 K\,km\,$s^{-1}$, respectively.  The beam size of $30\arcsec \times 20\arcsec$ is indicated in the lower-left corner of the Sgr~B2 map.}
    \label{fig:IR_RRL}    
\end{figure*}

Figure\,\ref{fig:IR_RRL} \FT{shows} 
contours of RRL detected regions on 
\FT{Pa$\alpha$ line}, MIR (21.3\,$\mu$m), and FIR (70 and 160\,$\mu$m) maps in our studied regions. Since the 
\FT{Pa$\alpha$} recombination line from HST \FT{does not} cover the Sgr\,B region, the upper maps of Figure\,\ref{fig:IR_RRL} only show the maps of 21.3, 70, and 160\,$\mu$m. In this Figure, the 160$\mu$m emission demonstrates limited overlap with RRL-detected regions, and the NIR recombination line displays some correlation with ionized regions, \fmaz{ particularly in the arched filaments in Radio Arc region, which are thermal gas structures \citep{yusef1987g0}}. Interestingly, bright regions in the 70$\mu$m emission exhibit a strong correlation with RRL ionized regions, while the 21.3$\mu$m emission, as the warmer dust component, shows a weaker correlation. \fmaz{ This can be due to absorption of 21\,$\mu$m emission toward these regions as Pa$\alpha$ emission should be more severely extincted \citep{scoville2003hubble}. This is investigated more in Section~\ref{subsec:extinction}. }



\section{Using the H67$\alpha$recombination line as the thermal tracer}\label{sec.separation} 

In this section, as introduced in Section\,\ref{sec.intro}, we use the thermal radio template (TRT) method to separate the thermal and nonthermal components of the MeerKAT 1.3\,GHz map of the CMZ based on RRLs. 
Unlike recombination lines at shorter wavelengths such as H$\alpha$ or Pa$\alpha$, extinction by dust grains is negligible for RRLs and therefore provides a more reliable tracer for free-free emission at the CMZ \citep{scoville2003hubble}. On the other hand, RRLs at longer wavelengths can be influenced by masing effects in non-LTE conditions and are stimulated lines and overestimate thermal emission \citep{gordon1990observational,bendo2017tests}. \cite{meng2019physical} studied RRLs in C and X bands of the VLA telescope, from H83$\alpha$ to H115$\alpha$ in parts of the Sgr\,B2 region and concluded that they are stimulated lines in this region and are under non-LTE conditions.

In this study, we investigated the H67$\alpha$ RRL of the ATCA telescope at 21.4\,GHz frequency to study whether this line can be a reliable line to trace free-free emission in the different parts of the CMZ. We first assume that this line is under LTE conditions. To measure thermal emission, the first step is to calculate the emission measure (EM) using the following relation that involves integrated line emission measured in units of $\rm K.km/s$ \citep{rohlfs2013tools}:

\begin{equation}
\rm
    \frac{\rm T_L \Delta v}{\rm K.km\,s^{-1}} = 6.13\times10^{2} \left(\frac{T_e}{K}\right)^{-1.5} \left(\frac{EM}{cm^{-6}pc}\right)\left(\frac{\nu_L}{GHz}\right)^{-1} 
\end{equation}

where \(\nu_L\) and \( \rm\Delta v\) indicate the frequency and the velocity width of the RRLs, and $\rm T_e$ is the electron temperature. Here, we adopt $\rm T_e = 7500\,K$ (as the mean value of the reported electron temperatures in the CMZ; \citealp{gaume1990sagittarius,mehringer1993radio,lang2001vla}) and $\nu_L = 21.4$\,GHz. The optical depth of the continuum emission at the continuum frequency (\(\rm \nu_c = 1.3\,GHz\)) can be calculated based on the EM using the equation \citep{oster1961emission}:

\begin{equation} \label{eq:ta_c}
\rm
\tau_c = 8.23\times10^{-2}\times\left(\frac{T_e}{K}\right)^{-1.35} \left(\frac{EM}{cm^{-6}pc}\right)\left(\frac{\nu_c}{GHz}\right)^{-2.1} 
\end{equation}

The brightness temperature of the radio continuum emission ($\rm T_c$) is calculated using the radiative transfer equation: 

\begin{equation}
\rm T_c = T_e (1 - e^{-\tau_c})   
\end{equation}

\begin{figure*}[!ht]
    \centering
    \includegraphics[width=1\textwidth]{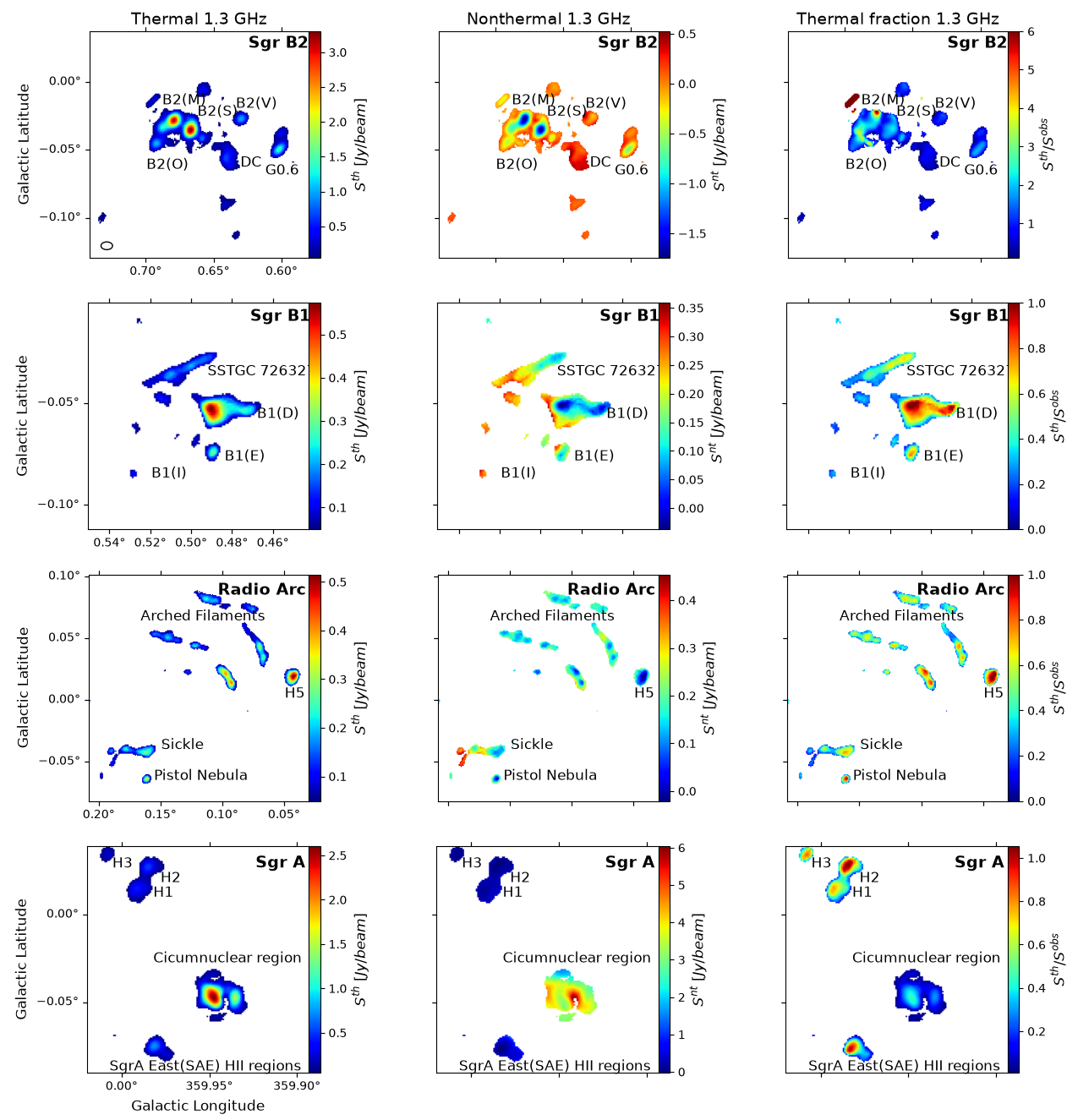}
    \caption{Maps of the thermal free-free emission (left), nonthermal synchrotron emission (middle) and thermal fraction (right) in Sgr~B2, Sgr~B1, Radio Arc, and Sgr~A regions at 1.3\,GHz frequency. The beam size of $30\arcsec \times 20\arcsec$, which belongs to the H67$\alpha$ observation, is shown in the lower left corner of Sgr~B2's thermal map.}
    \label{fig:separation}
\end{figure*}

In the Rayleigh-Jeans limit, we convert the brightness temperature to flux density to obtain the thermal emission. In the TRT method, the thermal emission is subtracted from the total continuum emission at the continuum frequency to obtain the nonthermal flux density at 1.3\,GHz.
Figure\,\ref{fig:separation} indicates the result of thermal/nonthermal separation using the H67$\alpha$ RRL. In bright parts of RRL-detected regions (red sources in thermal maps), the continuum thermal emission is high and even exceeds the observed RC emission, with nonthermal emission showing a negative result except at the center of Sgr\,A where the RC emission is notably bright. This finding suggests that the H67$\alpha$ line can be stimulated in some parts of the CMZ.

The main uncertainty in this section is the electron temperature. In the GC, the electron temperature is approximately between 5000\,K and
10000\,K \citep{gaume1990sagittarius,mehringer1993radio,lang2001vla}. The uncertainty of this assumption for the median thermal emission from H67$\alpha$ RRL is $\sim30\%$. Therefore, the $\rm T_e$ can impact the obtained fraction of thermal emission ($f^{th}$) significantly, which should be investigated separately in our targeted regions. In Sgr\,A and the Radio Arc regions, the reported mean electron temperature is $\rm 6000-7000\,K$ \citep{lang1997vla,lang2001vla,scoville2003hubble}. If we use $\rm T_e < 7000\,K$ for these regions, the negative nonthermal fluxes will disappear. On the other hand, for Sgr\,B1, the reported $\mathrm{T_e}$ variation is between $6000$ and $9000\,\mathrm{K}$ \citep{mehringer1992radio,simpson2018sofia}. While the mean value is still close to what we adopted for all regions, considering the lower limit ($\mathrm{T_e} = 6000\,\mathrm{K}$) can result in $f^{\mathrm{th}} < 1$ for this region and resolve the negative nonthermal flux densities. Nevertheless, even by considering the lower limit of this uncertainty, the negative nonthermal components and high thermal fraction in bright regions of Sgr\,B2 remain.

\section{discussion}\label{sec.discussion}

In this section, we explored these RRL-detected regions more deeply by analyzing the spectral index, RRL and FIR-to-Radio ratios, as well as dust extinction using our studied RRL.

\subsection{Radio Flux Ratios and the Spectral Index} \label{sec:spectral index}
\begin{figure*}[!ht]
    \centering
    \includegraphics[width=\textwidth]{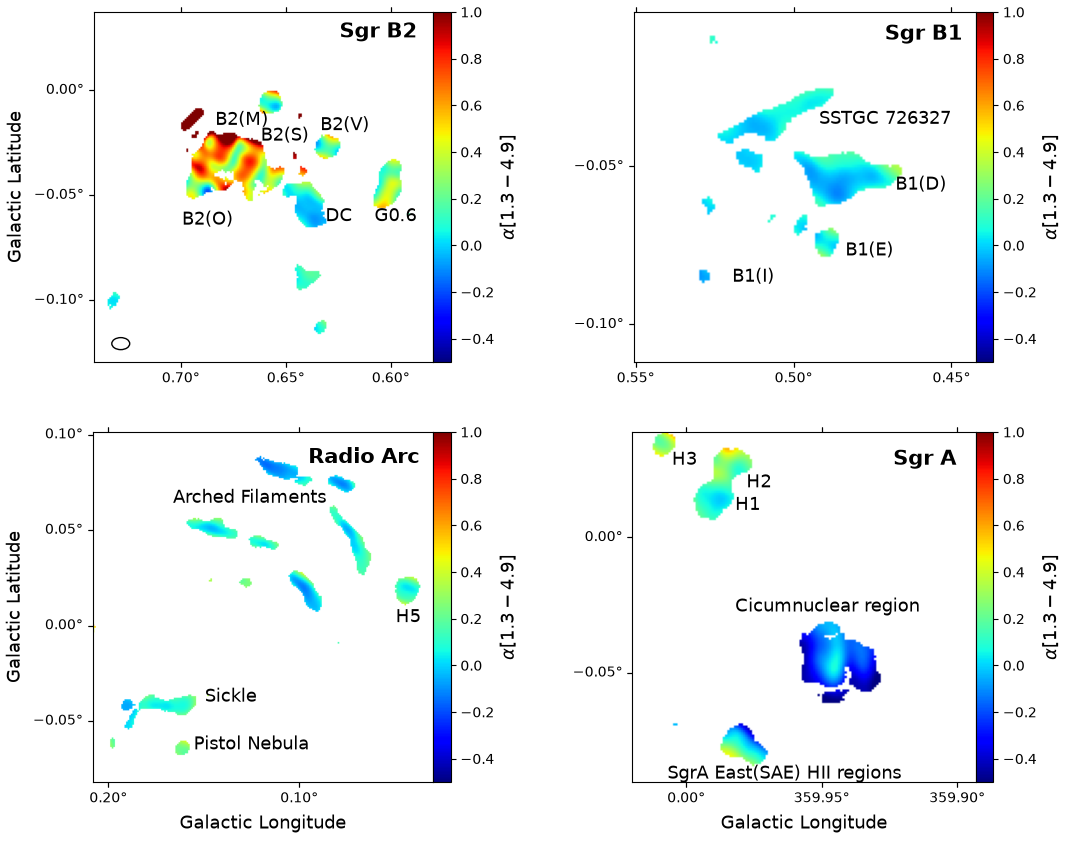}
    \caption{The spectral index between 1.3\,GHz and 4.9\,GHz in RRL-detected regions at $\sim$1\,pc resolution and above 3$\sigma$ RMS noise, across the Sgr\,B2, Sgr\,B1, Radio Arc, and Sgr\,A. }
    \label{spectral_indexc}    
\end{figure*}

To study the physics of these RRL-detected regions more profoundly, we measure the relative spectral index ($\alpha = Log (S_1/S_2)/Log(\nu_1/\nu_2)$) using the C-band data from the GLOSTAR survey \citep{brunthaler2021global} and L-band data from the MeerKAT telescope \citep{heywood20221}. Figure~\ref{spectral_indexc} presents the spectral index map derived from RC emissions at 1.3 and 4.9\,GHz in the RRL-detected regions in the Sgr\,B2, Sgr\,B1, Radio Arc, and Sgr\,A. In general, a spectral index between –0.1 and 2 is indicative of thermal emission in the optically thin and thick conditions, while values below –0.1 suggest optically thin nonthermal emission.  Our obtained spectral index ($\rm \alpha[1.3-4.9]$) shows a higher value in the Sgr\,B2 region and is mostly above -0.1, indicating optically thick conditions in an ongoing star-forming region. Conversely, the spectral index ranges around -0.1 in Sgr\,B1 and the Radio Arc region which show optically thin thermal structures. The Sgr\,B1 is a region with extended ionized structures that are not caused by a central excitation source like stellar clusters \citep{simpson2018sofia}. Additionally, a more negative spectral index is detected in the Sgr\,A region, while higher values appear in the ionized area around Sgr\,A$^{\star}$ and the HII regions.

The flux density contribution from the 2.73\,K cosmic microwave background (CMB) behaves less like a significant emission component and more like a small systematic offset \citep{Irfan2015}. A contribution of at most 1\% at 5\,GHz can introduce a change of up to 7\% in the spectral index.

\subsection{RRL ratio} \label{sec:RRL_ratio}
To investigate whether the H67$\alpha$ RRL is a reliable line as a thermal tracer and explore the stimulation of this RRL in our studied regions, we measure the ratio of two near RRLs from the SWAG survey in this section. Theoretical models indicate that the flux intensity of stimulated RRLs and frequency are anti-correlated \citep{rohlfs2013tools,shaver1978extragalactic}. Therefore, we measure the ratio of flux intensity of H66$\alpha$ ($\rm S_{H66}$) and H67$\alpha$ ($\rm S_{H67}$) recombination lines and multiply it in a normalization factor $\nu_{H67}/\nu_{H66}$. 

\begin{equation}
   \rm \eta = (\nu_{H67}/\nu_{H66}) \times(S_{H66}/S_{H67})
\end{equation}

When $\eta<1$, the H67$\alpha$ recombination line is stimulated, while $\eta=1$ holds in LTE conditions \citep{meng2019physical}. To investigate the impact of stimulation of the H67$\alpha$ line on the obtained thermal fraction in Section\,\ref{sec.separation}, we plot the $\eta$ parameter versus $f^{th}$ in Figure\,\ref{fig:eta_thermal}, assuming $T_e =7500$\,K. The corresponding figure assuming $T_e = 6000$\,K is provided in Appendix. The data points are color-coded according to the spectral index derived from the MeerKAT L-band observations ($\alpha_L$) to investigate the optical thickness at 1.3\,GHz simultaneously. In this Figure, the black dots represent the binned median values of $\eta$. The bin width is based on the median of thermal fraction errors (to prevent over-sampling of the noise while effectively isolating the structural dependence of $\eta$ on the thermal fraction), and vertical error bars denote the 16th–84th percentile range (sigma equivalent scatter) within each bin. In general, these scatter plots show that $\eta$ decreases with increasing thermal fraction before approaching a nearly constant value, although the trend differs between the four regions, reflecting their distinct physical environments and relative contributions of thermal and nonthermal emission. 

Within the bright parts of Sgr\,B2 where there is an excess of thermal fraction ($f^{th}_{\rm 1.3\,GHz}>1$) in Figure~\ref{fig:eta_thermal}, the average value of line ratio stays close to the theoretical LTE value ($\eta \approx 1$). This is consistent with the high electron densities expected in the dense star-forming cores of Sgr\,B2 \citep{mehringer1993radio}, where collisional processes can drive the level populations toward LTE \citep{gordon2002radio}. In a portion of Sgr\,B2 (Sgr\,B2(DS), Deep South), \cite{meng2019physical} also studied the ratio of VLA RRLs at 8$\arcsec$ resolution, which roughly covered by our H67$\alpha$ RRL data from ATCA observations (see Sgr\,B2 map of Figure~\ref{rc:h67contour}). On average, they obtained $\eta\sim$1, which is consistent with our mean value of 1.1 for this part of Sgr\,B2. On the other hand, in parts of Sgr\,B2 with $f^{th}_{\rm 1.3\,GHz}>1$, the $\alpha_L$ shows positive values at 1.3\,GHz frequency, and suggests that as this region is optically thick, the thermal emission exceeds the total RC emission. In Sgr\,B2, we also should mention that the small-scale spatial oscillations in the $\eta$ distribution are likely associated with imaging artifacts in the H66$\alpha$ data rather than coherent structures traced by both recombination lines. This interpretation is supported by the comparison of the integrated intensity distributions of H66$\alpha$ and H67$\alpha$.

\fmaz{Across the extended, diffuse shells of Sgr\,B1, the observed line ratio in Figure~\ref{fig:eta_thermal} drops below unity. This plot in Sgr\,B1 also shows $\alpha_L<1$. This result indicates that these RRLs can be stimulated in this region, and using them as the tracer of thermal emission can overestimate the obtained thermal emission. Nevertheless, the remarkable low value of $\eta$ in some parts of Sgr\,B1 can reflect instrumental recovery limits in extended diffuse gas for the H66$\alpha$ line rather than extreme non-LTE physical environments.}

\fmaz{In the Radio Arc region, across the thermal Arched Filaments and Sickle HII region, the observed line ratio remains near unity. These structures are illuminated by the nearby massive Arches and Quintuplet clusters, which provide the ionizing radiation responsible for the observed thermal emission. The ionized gas contains dense substructures with electron densities reaching $n_e \sim 10^3\text{--}10^4 \text{ cm}^{-3}$ \citep{lang2001vla,rodriguez2001large}. Under these conditions, collisional excitation keeps the level populations close to LTE, but some data points with $\eta<1$ show that H67$\alpha$ RRL can be partially in non-LTE conditions.}

\fmaz{Sgr\,A in Figure\,\ref{fig:eta_thermal} has much larger scatter at low thermal fractions and gradually approaches $\eta\simeq$1 as the emission becomes more thermal. The stimulated H66$\alpha$ RRL driven by the bright nonthermal continuum and compact sources like Sgr\,A$^{\star}$ can cause local enhancements in $\eta$. In Sgr\,A, fewer data points indicate $\eta$ with values of less than 1, and most of them are around $\eta=1$ and $\alpha_L\leq0$. This fact suggests that the H67$\alpha$ RRL in this region is close to LTE and $f^{th}_{\rm 1.3\,GHz}>1$ is detected because of the uncertainty of the electron temperature (see Section~\ref{sec.separation}). For instance, by choosing $\rm T_e=6000$\,K, the obtained $f^{th}_{\rm 1.3\,GHz}$ is less than 1 for all RRL-detected regions in Sgr\,A.}

\begin{figure*}[!ht]
    \centering
    \includegraphics[width=\textwidth]{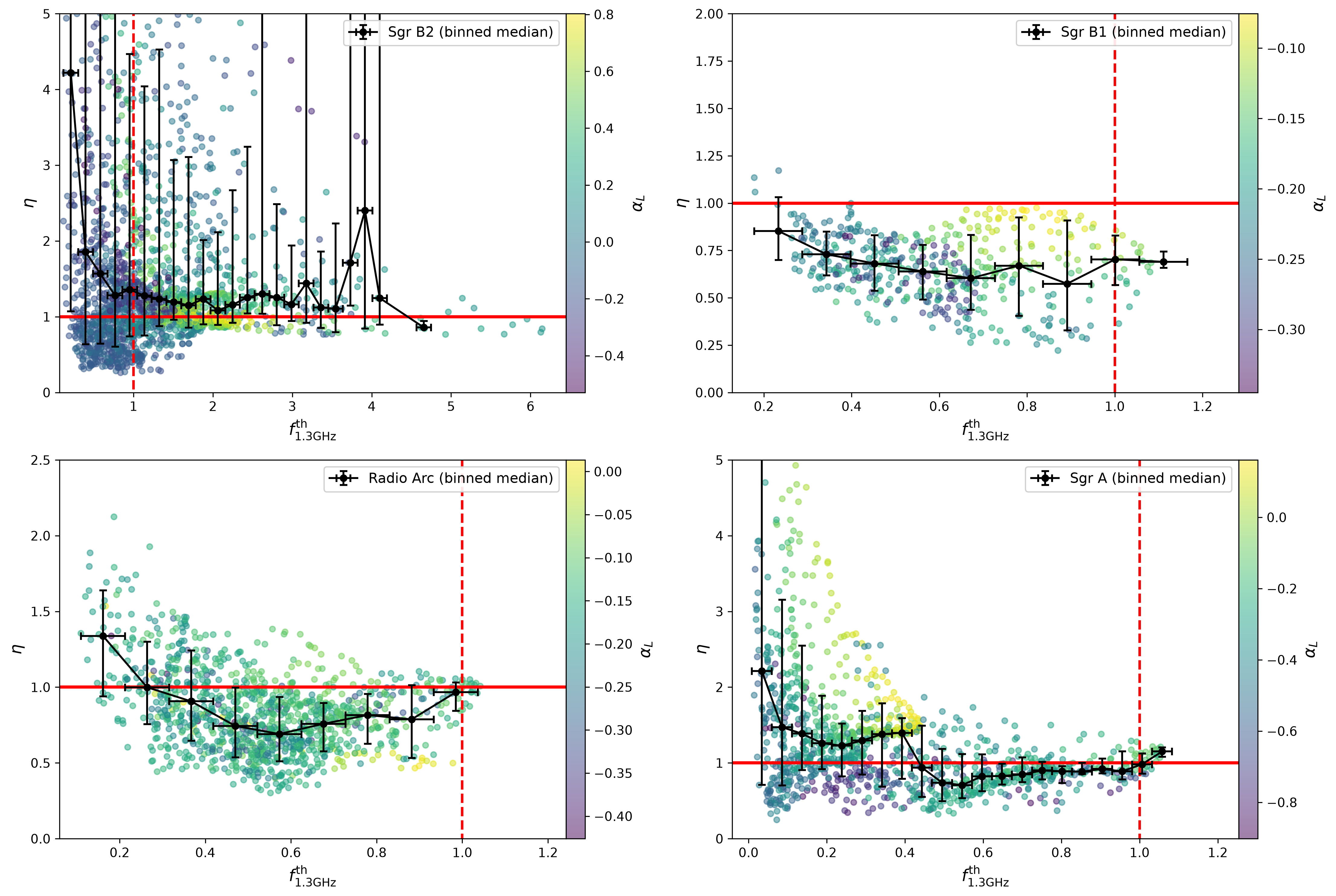}
    \caption{Scatter plots of $\eta$ versus the thermal fraction at 1.3\,GHz, $f^{\rm th}_{1.3\,\mathrm{GHz}}$, within the Sgr\,B2, Sgr\,B1, Radio Arc, and Sgr\,A regions, colored with the color indicating the MeerKAT L-band spectral index, $\alpha_{\rm L}$. We assumed $\rm T_e = 7500\,K$ for the thermal fraction. The black circles connected by solid lines represent the median $\eta$ values in bins of thermal fraction, with error bars showing the 16th and 84th percentiles. The horizontal red line marks $\eta = 1$, while the vertical dashed red line indicates $f^{\rm th}_{1.3\,\mathrm{GHz}} = 1$.
    \label{fig:eta_thermal}.}    
\end{figure*}

\subsection{FIR-to-Radio Ratio}\label{sec:70}

\begin{figure*}[!ht]
    \centering  \includegraphics[width=1\textwidth]{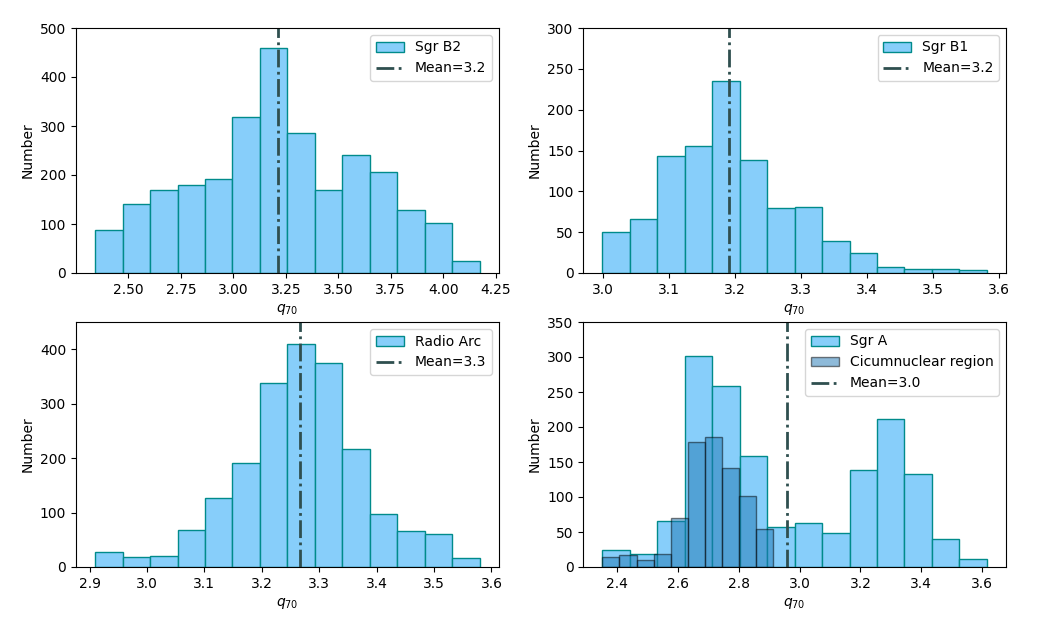}
    \caption{The histogram distribution of $q_{70}$  in Sgr\,B2, Sgr\,B1, Radio Arc, and Sgr\,A as well as the circumnuclear region.}
    \label{hist-q}
\end{figure*}

In this section, \fmaz{ to further investigate the physical properties of RRL-detected regions across the CMZ and gain deeper insight into their IR/radio emissions, we measure the FIR-to-radio continuum ratio and compare it with characteristic values observed in galactic disks.} The 70\,$\mu$m emission experiences less extinction than MIR emissions, and its bright regions show a strong correlation with the bright part of H67$\alpha$ line emission (Figure~\ref{fig:IR_RRL}). Therefore, we calculate the logarithmic ratio of 70\,$\mu$m to radio continuum emission, known as the $q_{70}$-parameter \citep{appleton2004far,murphy2006initial}:

\begin{equation}
    q_{70} = \log_{10}\left(\frac{S_{70}}{S_{\rm RC}}\right),
\end{equation}
where $S_{70}$ is the flux of the FIR emission at 70\,$\mu$m wavelength in Jy/beam, and $S_{\rm RC}$ is the flux of RC emission of the MeerKAT map at 1.3\,GHz frequency in Jy/beam. We calculate this parameter for the above 3$\sigma$ rms noise \FT{levels} of the FIR and radio maps in the RRL-detected regions. In Figure\,\ref{hist-q}, the histogram distributions of this parameter in Sgr\,B2, Sgr\,B1, Radio Arc, and Sgr\,A are shown with mean values of 3.21$\pm$0.01, 3.19$\pm$0.01, 3.27$\pm$0.01 and 2.96$\pm$0.01, respectively, \FT{which are larger than the reported mean values for disks of galaxies 
\citep{murphy2011calibrating,nasirzadeh2024radio}.}

\fmaz{ At the 1.3\,GHz frequency of MeerKAT, intense local emission from warm dust ($70\,\mu\text{m}$) in thermal dense ionized regions (see high thermal fraction in Section\,\ref{sec.separation}), naturally can yield higher $q_{70}$ ratios than those measured across broad galactic disk apertures. On the other hand, the 1.3\,GHz RC emission can be optically thick in the RRL-detected regions.} As \FT{shown} in Section\,\ref{sec:spectral index}, the RC emission is optically thick in the Sgr\,B2 region, and therefore in other regions the 70$\mu$m emission is stronger. 

\fmaz{In addition, two distinct distributions are evident in the Sgr\,A region shown in Figure~\ref{hist-q}. One belongs to the circumnuclear region, and the second one belongs to other HII regions in Sgr\,A. The dusty region in the vicinity of the supermassive black hole located in the GC (Sgr\,A$^{\star}$) shows \FT{smaller} $q_{70}$ for this region ($q_{70}=2.71\pm0.01$) in comparison to other ionized regions, which highlights the strong RC emission there.}

\FT{\subsection{Measurement of Pa$\alpha$ Dust Attenuation toward the GC Using H67$\alpha$ line}\label{subsec:extinction}}

In addition to using H67$\alpha$ RRL directly as the thermal tracer in the CMZ, we can also employ it indirectly to correct for the extinction of other recombination lines at shorter wavelengths.
As noted in Section~\ref{sec:maps}, the Pa$\alpha$ recombination line is affected by extinction, making extinction correction a crucial first step when studying NIR recombination lines in dusty regions like the CMZ. We estimate extinction across this region using the ratio of recombination lines at NIR (Pa$\alpha$ at 1.87\,$\mu$m) and radio (H67$\alpha$ at 1.4\,cm) wavelengths. The RRLs experience negligible extinction, and only Pa$\alpha$ line emission is significantly extinguished by dust. Therefore, using the ratio of NIR to radio recombination lines, the dust extinction can be obtained \citep{scoville2003hubble}. \fmaz{ In this subsection, we only investigate the Radio Arc and Sgr\,A as the Sgr\,B region is not covered by the Pa$\alpha$.} Under the assumption of LTE condition for the RRLs, the intrinsic Pa$\alpha$/H67$\alpha$ ratio in unit of $\rm ergs^{-1}cm^{-2}(mJykms^{-1})^{-1}$ is calculated by:

\begin{equation}
\rm \frac{F_{pa}}{F_{RRL}} = 4.977\times 10^{12}\times \left(\frac{T_e}{6000}\right)^{0.63}\times\left(\frac{\nu}{8.3 GHz}\right)^{-1},  
\end{equation}
that is introduced by \cite{scoville2003hubble} for RRLs from \cite{rohlfs2013tools}. The $\nu$ and $\rm T_e$ are the radio frequency and electron temperature, which are considered 21.38\,GHz (RRL frequency) and 7500\,K in this study. The reported $\rm T_e$ in the arched filaments and central parsec of the galaxy is between 5000\,K and 10000\,K \citep{lang2001vla,zhao2010high}. We consider the average value, and the uncertainty of this assumption for the obtained parameters in this subsection is less than 10\%.

From the observed flux ratio using Pa$\alpha$ and H67$\alpha$ we can estimate the visual extinction ($A_V$) following the formula \citep{scoville2003hubble}:

\begin{equation}
\rm A_V = 18.1 \times \log\left(\frac{F_{pa\alpha}/F_{RRL,intrinsic}}{F_{pa\alpha}/F_{RRL,observed}}\right)
\end{equation}

The obtained mean value of $\rm A_V$ in RRL-detected regions of Sgr\,A and Radio Arc regions is 20.7$\pm$0.1. These mean values for each sub-region are also listed in Table~\ref{table:3}. 
\cite{scoville2003hubble} used the H92$\alpha$ RRL to measure the extinction and obtained the median value of $\rm A_V = 31.1$ in Sgr\,A West, which lies within our study region in the circumnuclear region. As we showed in this study and discussed by \cite{gordon1990observational}, at longer wavelengths, some emission mechanisms can stimulate RRLs and put them under non-LTE conditions. \cite{meng2019physical} indicated that the H92$\alpha$ RRL is under non-LTE conditions in some parts of the Sgr\,B2 region. For this reason, the H67$\alpha$ RRL, which originates from a lower energy level, can be a more reliable tracer of free-free emission under the LTE assumption in the Radio Arc and Sgr\,A. \fmaz{ As discussed in Section~\ref{sec:RRL_ratio}, the H67$\alpha$ line in the bright HII regions of the Arc and Sgr\,A is close to LTE. However, near Sgr\,A$^*$, where nonthermal emission dominates and the thermal fraction is lower, this assumption introduces higher uncertainty, and the measured $\rm A_V$ can be a bit different from the real value.}

\begin{table} 
\centering
\caption{The mean values of $A_V$ and $\tau_{pa}$ in ionized regions of Sgr\,A and Radio Arc.}           
\begin{tabular}{ccc}
\hline\hline             
Regions &$A_V$&$\tau_{pa}$\\    
\hline
circumnuclear region&23.48$\pm$0.24&2.99$\pm$0.03\\
 Sgr A East HII regions&22.11$\pm$0.28&2.81$\pm$0.04\\
H HII regions&20.59$\pm$0.14&2.62$\pm$0.02\\
Arched Filaments&20.07$\pm$0.11&2.55$\pm$0.01\\
Pistol Nebula&17.76$\pm$0.38&2.26$\pm$0.05 \\
 Sickle&17.15$\pm$0.17&2.18$\pm$0.02\\  
 \hline
\end{tabular}
\label{table:3}
\end{table}

\begin{figure}[!ht]
	\centering
	\includegraphics[width=\columnwidth]{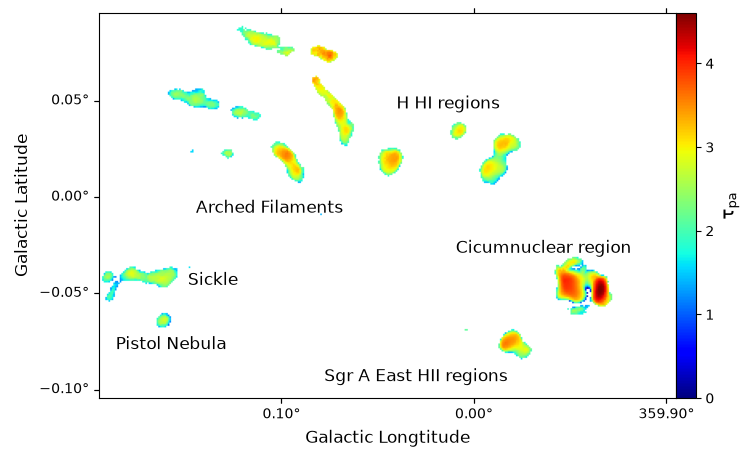}
	\caption{The map of $\rm \tau_{pa\alpha}$ in RRL-detected regions of Sgr\,A and Radio Arc above 5$\sigma$ RMS background.}
	\label{pic:tau}    
\end{figure}

In the end, to determine the optical depth at the $1.87\,\mu\text{m}$ Pa$\alpha$ wavelength in the NIR ($\tau_{\text{Pa}\alpha}$), we first derive $\rm A_{Pa\alpha}$ by dividing the obtained $\rm A_V$ value by 7.24 ($\rm A_{Pa\alpha} = A_V / 7.24$; \cite{rieke1985interstellar,scoville2003hubble}). Then, using the relation $\tau_{\text{Pa}\alpha} = A_{\text{Pa}\alpha} / 1.086$, we can compute $\tau_{\text{Pa}\alpha}$. Figure~\ref{pic:tau} indicates the map of $\tau_{\text{Pa}\alpha}$ in RRL-detected regions of Sgr\,A and Radio Arc, as Pa$\alpha$ data don't cover Sgr\,B region, and also the H67$\alpha$ map shows remarkable emission in these two regions. 

The principal advantage of using recombination line ratio to measure extinction is that the obtained $\tau_{\text{Pa}\alpha}$ directly yields the effective optical depth without requiring any additional scaling factor. Estimating extinction from dust continuum emission provides an upper limit to the $A_V$, as it traces the total integrated dust column along the line of sight, including material located behind the region of interest \citep{dickinson2003towards}.

\section{Summary and Conclusions}\label{sec.conclusion}
In this paper, we study the ionized regions detected via the H$67\alpha$ radio recombination line and evaluate its effectiveness in tracing thermal emission within complex, intense environments like the Galactic Center (GC). We separate the thermal and nonthermal components of the well-known MeerKAT radio continuum (RC) map using the Thermal Radio Template (TRT) method. Below, we summarize our main findings:

\begin{itemize}

 \item \fmaz{ The distribution of the RRL-detected regions shows a stronger overlap with bright regions in the MeerKAT 1.3\,GHz map and the 70\,$\mu$m dust continuum emission. This result indicates that the bright radio continuum and 70\,$\mu$m emission trace ionized and warm thermal regions, while the 160\,$\mu$m emission traces cold dust. In some sub-regions, the lack of consistency of the Pa$\alpha$ and 21\,$\mu$m emissions with the H67$\alpha$ RRL may be due to high extinction.}

    \item With the H67$\alpha$ recombination line, we measure thermal emission and obtain the nonthermal emission from the MeerKAT 1.3\,GHz map. Some negative nonthermal flux density indicates that, besides uncertainty in electron temperature in various regions, the stimulation of RRL at 21.4\,GHz frequency or the optical thickness of the RC map at 1.3\,GHz frequency can play a role.

    \item The obtained spectral index between the C and L bands shows that in the star-forming Sgr\,B2 region, the preclusters of the B2(M) and B2(S) regions, and some HII regions are optically thick. The $\alpha[1.3-4.9]$ also indicates a slightly optical thickness in some parts of the Radio Arc.

    \item Along with the spectral index, we also measure the ratio of H66$\alpha$ to H67$\alpha$ ($\eta$) flux densities to detect the possibility of stimulation of these lines from the SWAG survey. We can see that mostly in Sgr\,B1, the H67$\alpha$ RRL can be slightly stimulated with $\eta<1$, and in Sgr\,B2, Sgr\,A, and Radio Arc regions it is generally near LTE. \fmaz{In the end, after excluding non-LTE ($\eta < 1$) and optically thick ($\alpha > 0$) regions, the resulting median thermal fraction is $57.7\%$.}

    \item The FIR (70\,$\mu$m) to radio (1.3\,GHz) ratio ($\rm q_{70}$) shows a higher value than that of galactic disks, with the median value of 3.2, except in the circumnuclear region with median value of 2.7 and strong radio continuum emission. This result highlights that in RRL-detected regions within the CMZ, the $70\,\mu\text{m}$ emission is enhanced because embedded stars are actively forming within the dust or the intense, widespread interstellar radiation field continuously heats warm dust and small grains across large volumes. In addition, in the Sgr\,B2 region, optical depth effects can attenuate the radio continuum emission, contributing to a higher ratio.

    \item In addition to using the H$67\alpha$ line as a thermal tracer, we use the flux density ratio of Pa$\alpha$ to H$67\alpha$ to directly estimate the effective optical depth at $1.87\,\mu\text{m}$ (the Pa-$\alpha$ wavelength), which is crucial for studying extinction-affected recombination lines such as Pa$\alpha$.
    

\end{itemize}
\begin{acknowledgments}
F.S.T. acknowledges support from the DYNAVERSE Cluster of Excellence (Cologne–Bonn), funded by the Deutsche Forschungsgemeinschaft (DFG, German Research Foundation) under Germany’s Excellence Strategy – EXC 3037 – 533607693.
V.O. is supported by the Collaborative Research Center 1601 (SFB 1601 sub-project A6) funded by the Deutsche Forschungsgemeinschaft (DFG, German Research Foundation) – 500700252.
We acknowledge the use of radio data from the Karl G. Jansky Very Large Array (VLA), operated by the National Radio Astronomy Observatory (NRAO), the Australia Telescope Compact Array (ATCA) as part of the Survey of Water and Ammonia in the Galactic Center (SWAG), and the MeerKAT radio telescope.
The National Radio Astronomy Observatory and Green Bank Observatory are facilities of the U.S. National Science Foundation operated under cooperative agreement by Associated Universities, Inc.
The Australia Telescope Compact Array is part of the Australia Telescope National Facility (ATNF), which is operated by CSIRO.
The MeerKAT telescope is operated by the South African Radio Astronomy Observatory, which is a facility of the National Research Foundation, an agency of the Department of Science and Innovation.

\end{acknowledgments}

%




\appendix  \label{appendix}
As discussed in Section~\ref{sec.separation}, the electron temperature is one of the sources of uncertainty in calculating the thermal fraction. Here, we show that adopting a lower estimate of the electron temperature (e.g., 6000\,K) results in a thermal fraction below 1 in all regions except Sgr\,B2.

\begin{figure}[h!]
    \centering
    \includegraphics[width=1\linewidth]{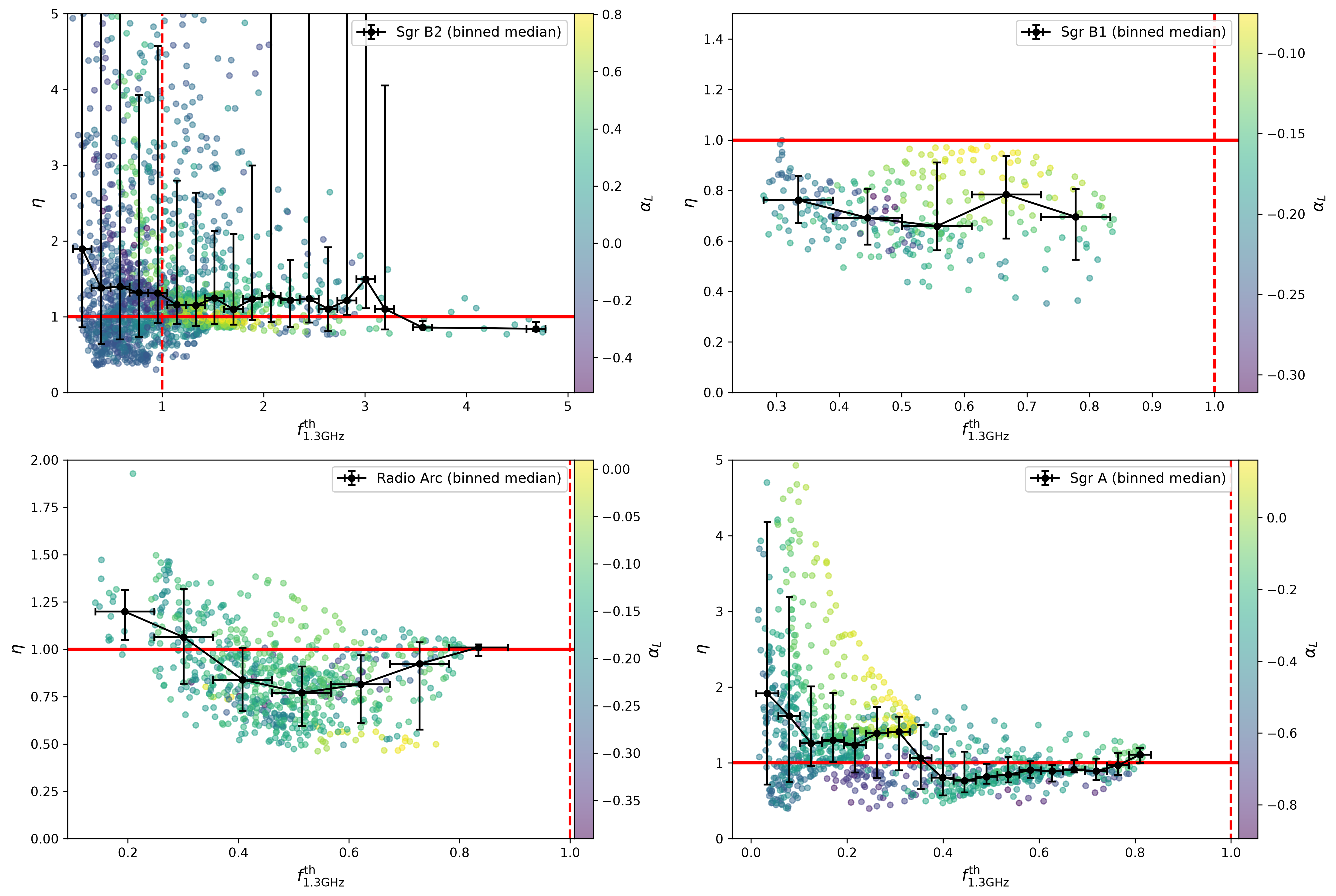}
    \caption{ Scatter plots of $\eta$ versus the 1.3\,GHz thermal fraction ($f^{\rm th}_{1.3\,\mathrm{GHz}}$, assuming $\rm T_e = 6000\,K$) for the Sgr\,B2, Sgr\,B1, Radio Arc, and Sgr\,A regions, color-coded by the MeerKAT L-band spectral index ($\alpha_{\rm L}$). Connected black circles show the median $\eta$ per $f^{\rm th}_{1.3\,\mathrm{GHz}}$ bin, with error bars spanning the 16th--84th percentiles. The solid horizontal and dashed vertical red lines mark $\eta = 1$ and $f^{\rm th}_{1.3\,\mathrm{GHz}} = 1$, respectively.}
    \label{fig:appendix}
\end{figure}









\bibliography{reference}{}
\bibliographystyle{aasjournal}



\end{document}